\documentclass[a4paper]{article}
\usepackage[a4paper,margin=22mm]{geometry}
\usepackage{siunitx, subcaption, here, amsmath, mathtools, booktabs, tabularx}
\usepackage{graphicx}
\usepackage[numbers,square,sort&compress]{natbib}
\usepackage[hidelinks]{hyperref}

\providecommand{\doi}[1]{%
  \href{https://doi.org/#1}{%
    \nolinkurl{https://doi.org/#1}}%
}

\allowdisplaybreaks

\title{Distal relocation of the axon initial segment enhances neuronal excitability while suppressing network synchrony}

\author{
Kousuke Nishimoto$^{1}$,
Hiroaki Ito$^{2}$,
Hiroyuki Kitahata$^{2}$,
and Jun-nosuke Teramae$^{1}$\\
\small $^{1}$Graduate School of Informatics,
Kyoto University, Kyoto, 606-8501, Japan\\
\small $^{2}$Graduate School of Science,
Chiba University, Chiba, 263-8522, Japan\\
}
\date{}

\begin{document}
\maketitle

\begin{abstract}
The axon initial segment (AIS) is a specialized axonal compartment where action potentials are initiated. Experimental studies have revealed that activity-dependent plasticity of the AIS contributes to the homeostatic regulation of neuronal excitability. However, increased excitability at the single-cell level promotes excessive network synchrony, leading to pathological seizure activity. How cellular excitability can be restored without excessive network synchrony remains unclear. Here, we show that AIS relocation provides a mechanism for enhancing cellular excitability while suppressing excessive network synchrony. Using a biophysically detailed model, we find that increasing the soma–AIS distance reduces the rheobase while counterintuitively increasing the firing period, analytically elucidating the underlying mechanism, Somato–AIS Drive Alternation (SDA). Network simulations further indicate that global synchrony in recurrent networks decreases with increasing soma–AIS distance. These findings reveal a functional role for AIS plasticity in regulating both cellular excitability and collective network dynamics, suggesting its potential importance for stable neural computation.
\end{abstract}

\section{Introduction}
Neural circuits must maintain stable activity despite continuous changes in external inputs and internal conditions. Homeostatic plasticity plays a fundamental role in this regulation by compensating for persistent changes in neuronal activity. For example, synaptic strengths are adjusted in response to prolonged increases or decreases in neural activity, thereby stabilizing neuronal firing \citep{TurrigianoEtAl1998,TurrigianoNelson2004,Davis2013}. In addition to such synaptic mechanisms, intrinsic plasticity regulates neuronal excitability through changes in membrane properties, firing thresholds, and the expression and distribution of voltage-gated ion channels \citep{DesaiEtAl1999,LamboTurrigiano2013}. 

However, restoring the excitability of individual neurons does not necessarily ensure the stability of network activity. Increased cellular excitability can elevate firing rates and, under certain conditions, promote excessive network synchronization. Such synchronization is closely associated with epileptiform activity \citep{JiruskaEtAl2013}, and homeostatic recovery of excitability following prolonged activity blockade can induce seizure-like activity \citep{TrasandeRamirez2007}. These observations raise a fundamental question of how cellular excitability can be restored without promoting excessive network synchrony.

The axon initial segment (AIS) is a potential cellular substrate for resolving this problem. Located near the soma, the AIS serves as the primary site of action potential initiation and plays a crucial role in determining neuronal excitability through its high density of voltage-gated Na$^+$ and K$^+$ channels \citep{KoleEtAl2008,KoleStuart2012,Leterrier2018}. Experimental studies have revealed that the AIS undergoes activity-dependent structural and functional plasticity \citep{YamadaKuba2016,FrealHoogenraad2025}. For example, auditory deprivation induces AIS elongation and an increase in whole-cell Na$^+$ current, thereby enhancing neuronal excitability \citep{KubaEtAl2010}. Conversely, chronic elevation of neuronal activity can induce distal relocation of the AIS, accompanied by reduced excitability \citep{GrubbBurrone2010}. These findings suggest that AIS plasticity contributes to homeostatic regulation of neuronal activity, although its functional consequences depend on the specific changes in AIS properties and neuronal morphology.

In particular, the relationship between AIS position and neuronal excitability is more complex than might be expected from the distance between the soma and the site of action potential initiation. Theoretical studies have shown that increasing the soma--AIS distance can lower the somatic spike threshold through increased electrical isolation of the AIS, consistent with experimental observations of reduced spike thresholds following an increase in axial resistance \citep{Brette2013,GulledgeBravo2016,GoethalsBrette2020,FeketeEtAl2021}. AIS position also influences action-potential waveforms and spike timing, with functional implications for binaural coincidence detection and somatic action-potential generation \citep{KubaEtAl2006,HamadaEtAl2016}. Furthermore, theoretical work has demonstrated that increasing the soma--AIS distance can broaden the dynamical bandwidth of neuronal responses, improving their ability to follow rapidly fluctuating inputs \citep{VerbistEtAl2020}. These findings indicate that AIS position regulates not only the threshold for action potential initiation but also the temporal properties of neuronal responses. Nevertheless, how these effects shape repetitive firing and, ultimately, the collective dynamics of neural networks remains poorly understood.

Here, we show theoretically that AIS relocation can enhance cellular excitability while suppressing excessive network synchrony. Using a biophysically detailed multicompartment model, we find that increasing the soma--AIS distance reduces the rheobase, indicating enhanced responsiveness to external inputs. Surprisingly, the same manipulation decreases the firing frequency under sustained input, revealing that neuronal excitability and repetitive firing can be regulated in opposite directions. We identify the reversal of electrical drive between the soma and AIS during repetitive firing as the underlying mechanism of these opposing effects, a phenomenon we term Somato--AIS Drive Alternation (SDA). Through an analytically tractable two-compartment model, we show how AIS relocation attenuates the bidirectional axial currents associated with SDA, thereby reducing firing frequency despite increasing cellular excitability. Network simulations demonstrate that this combination of effects reduces network synchrony and prevents seizure-like network states. Our results show how the spatial organization of the action-potential initiation site regulates both single-neuron and network dynamics, revealing an important role for AIS plasticity in ensuring stable neural computation.

\section{Methods}
\subsection{Multicompartment model}
We constructed a multicompartment model based on that of Gulledge and Bravo \citep{GulledgeBravo2016}. The model consisted of a soma, dendrites, unmyelinated axonal segments, an axon initial segment (AIS), myelinated axonal segments, nodes of Ranvier, and an axon terminal, and was implemented using the NEURON simulator \citep{HinesCarnevale1997} (Fig.~\ref{fig:mc_rheobase}A). Unlike the original model, which employed the ion-channel kinetics of Mainen and Sejnowski \citep{MainenSejnowski1996}, we used the standard Hodgkin--Huxley model in NEURON \citep{HodgkinHuxley1952} at its default temperature of \SI{6.3}{\degreeCelsius} for simplicity.

The soma was modeled as a cylinder with a length and diameter of \SI{20}{\micro\metre}. Four dendrites, each \SI{300}{\micro\metre} long, were connected to the center of the soma. Along each dendrite, the diameter tapered linearly from \SI{2.5}{\micro\metre} at the proximal end to \SI{0.5}{\micro\metre} at the distal end. The Na$^+$- and K$^+$-channel conductance densities, $\bar g_{\mathrm{Na}}$ and $\bar g_{\mathrm{K}}$, also decreased linearly from \SI{0.01}{\siemens\per\centi\metre\squared} to \SI{0.002}{\siemens\per\centi\metre\squared}. The unmyelinated axonal segments and AIS had a diameter of \SI{1.5}{\micro\metre}. The specific membrane capacitance was $C_m=\SI{0.1}{\micro\farad\per\centi\metre\squared}$ in the myelinated segments and $C_m=\SI{1}{\micro\farad\per\centi\metre\squared}$ elsewhere. The axial resistivity was $R_a=\SI{100}{\ohm\centi\metre}$ in all sections. The AIS length was fixed at $L_{\mathrm{AIS}}=\SI{30}{\micro\metre}$, with conductance densities of $\bar g_{\mathrm{Na}}=\SI{1.0}{\siemens\per\centi\metre\squared}$ and $\bar g_{\mathrm{K}}=\SI{0.2}{\siemens\per\centi\metre\squared}$ to represent the high density of voltage-gated ion channels in the AIS. In the soma, unmyelinated axonal segments, and axon terminal, $\bar g_{\mathrm{Na}}=\bar g_{\mathrm{K}}=\SI{0.01}{\siemens\per\centi\metre\squared}$. At the nodes of Ranvier, $\bar g_{\mathrm{Na}}=\SI{0.2667}{\siemens\per\centi\metre\squared}$ and $\bar g_{\mathrm{K}}=\SI{0.0667}{\siemens\per\centi\metre\squared}$. The myelinated axon consisted of 20 passive sections, each \SI{100}{\micro\metre} long and \SI{1}{\micro\metre} in diameter, separated by 19 nodes of Ranvier that were \SI{1}{\micro\metre} long and \SI{1.5}{\micro\metre} in diameter. The axon terminal branched from the final node of Ranvier and was modeled as an active section with a length and diameter of \SI{1}{\micro\metre}. The leak conductance density was 1/15000 \si{\siemens\per\centi\metre\squared} in active Hodgkin--Huxley sections and 1/150000 \si{\siemens\per\centi\metre\squared} in myelinated sections, with a reversal potential of \SI{-70}{\milli\volt} in both cases. Simulations were performed with a fixed time step of $\mathrm{d}t=\SI{0.02}{\milli\second}$ and an initial membrane potential of \SI{-70}{\milli\volt}.

For spatial discretization, the number of segments, $n_{\mathrm{seg}}$, was set to 11 for the soma, 101 for each dendrite, 30 for the AIS, 101 for each myelinated axonal section, 3 for each node of Ranvier, and 10 for the axon terminal. Because the lengths of the unmyelinated axonal segments proximal and distal to the AIS varied with AIS position, their values of $n_{\mathrm{seg}}$ were determined by their lengths. Specifically, each section was divided into $\lfloor L \rfloor+1$ computational segments, where $L$ is its length in micrometers and $\lfloor \cdot \rfloor$ denotes the floor function. For example, an axonal section of length \SI{20.1}{\micro\metre} was divided into 21 computational segments, ensuring a spatial resolution of less than \SI{1}{\micro\metre} in these sections.

We defined the soma--AIS distance, $L_{\mathrm{gap}}$, as the distance from the distal end of the soma to the proximal end of the AIS and varied it from \SI{10}{\micro\metre} to \SI{70}{\micro\metre}. The AIS length was kept constant at $L_{\mathrm{AIS}}=\SI{30}{\micro\metre}$, while the length $L_{\mathrm{distal}}$ of the unmyelinated axonal segment between the distal end of the AIS and the first myelinated section decreased as $L_{\mathrm{gap}}$ increased. Thus, the AIS was relocated distally while maintaining a constant total length of the unmyelinated axon, $L_{\mathrm{gap}}+L_{\mathrm{AIS}}+L_{\mathrm{distal}}=\SI{100}{\micro\metre}$.

\subsection{Numerical analysis of the multicompartment model}

To quantify single-cell excitability, we varied the amplitude of the sustained current injected into the soma. Rheobase was defined as the minimum current required for an action potential initiated at the AIS to propagate to the axon terminal and raise the terminal membrane potential above \SI{0}{\milli\volt}. For rheobase measurements, the initial membrane potential was \SI{-70}{\milli\volt} throughout the model, and current injection began \SI{100}{\milli\second} after the start of the simulation.

We measured the dependence of the firing period and refractory period on $L_{\mathrm{gap}}$ while fixing the sustained somatic current at \SI{0.9}{\nano\ampere}. To measure the refractory period, we applied a brief, strong current pulse to the soma at different delays after the peak of a reference spike. The reference spike was selected as the second-to-last local maximum of the AIS membrane potential in a \SI{300}{\milli\second} unperturbed simulation. A rectangular pulse of \SI{70}{\nano\ampere} with a duration of \SI{0.02}{\milli\second} was injected into the soma after a delay $d$ from the reference spike peak. The response was evaluated at the axon terminal. A terminal spike was identified when the membrane potential crossed \SI{-20}{\milli\volt} upward and subsequently reached a peak of at least \SI{0}{\milli\volt}, after first returning below \SI{-20}{\milli\volt} following the reference terminal spike. Let $\tau$ denote the time of the terminal peak corresponding to the reference AIS spike, relative to the reference AIS peak. A pulse was considered successful if another terminal spike peaked between $\tau+d+\SI{0.1}{\milli\second}$ and $\tau+d+\SI{5}{\milli\second}$, at least \SI{0.1}{\milli\second} before the next unperturbed terminal spike. We searched delays over one unperturbed AIS firing period and defined the refractory period as the earliest successful delay, with a resolution of $\mathrm d t=\SI{0.02}{\milli\second}$.

The axial current between the soma and AIS, $I_{s\rightarrow a}$, was calculated by dividing the voltage difference between the proximal end of the AIS and the center of its first segment by the axial resistance of that segment. Positive $I_{s\rightarrow a}$ denotes current flowing from the soma toward the AIS.
After excluding the initial transient, we classified the axial current according to the relative membrane potentials at the center of the soma, $V_{\mathrm{soma}}$, and at the center of the AIS, $V_{\mathrm{AIS}}$. Specifically, we distinguished between periods of soma-to-AIS drive ($V_{\mathrm{soma}}>V_{\mathrm{AIS}}$) and AIS-to-soma drive ($V_{\mathrm{soma}}<V_{\mathrm{AIS}}$). The axial current was averaged over time separately for each direction of drive.

\subsection{Coupled multicompartment neurons}

To examine how AIS relocation affects synchronous activity, we simulated two identical multicompartment neurons coupled bidirectionally. Synaptic input was distributed equally across the four dendrites of each neuron. When the presynaptic axon-terminal membrane potential exceeded \SI{0}{\milli\volt}, a synaptic input $I_{\mathrm{syn}}$ was delivered to each dendrite after a delay of \SI{2.0}{\milli\second}, according to
\begin{align}
    I_{\mathrm{syn}}=w\cdot\frac{\tau_2}{\tau_2-\tau_1}\left(\frac{\tau_2}{\tau_1}\right)^{\frac{\tau_1}{\tau_2-\tau_1}}(e^{-t/\tau_2}-e^{-t/\tau_1})(V_{\mathrm{dend}}-E_{\mathrm{syn}}).\label{eq:exp2syn}
\end{align}
Here, $t$ is the time elapsed since the end of the synaptic delay, $w=\SI{0.0063}{\micro\siemens}$, $\tau_1=\SI{0.5}{\milli\second}$, $\tau_2=\SI{2.9}{\milli\second}$, and $E_{\mathrm{syn}}=\SI{0}{\milli\volt}$. The prefactor depending on $\tau_1$ and $\tau_2$ normalized the peak synaptic conductance to $w$. To exclude the initial transient, synaptic coupling was disabled for the first \SI{50}{\milli\second} by setting $w=0$. Sustained somatic currents of \SI{0.9}{\nano\ampere} were initiated in the two neurons with an onset-time difference of \SI{0.02}{\milli\second}, after which $w$ was switched to its specified value. Synchrony was quantified over the interval $t=\SIrange[range-phrase=-,range-units=single]{150}{250}{\milli\second}$ using the phase difference, defined as the mean spike-time difference divided by the uncoupled firing period.

\subsection{Network of multicompartment neurons}

We simulated an all-to-all network of 64 identical multicompartment neurons and examined how synchronous activity depended on $L_{\mathrm{gap}}$. Self-connections were excluded, and each synapse targeted one of the four dendrites of the postsynaptic neuron, selected at random. Unlike the two-neuron model, in which synaptic inputs were distributed equally across all four dendrites, each connection in the network targeted a single dendrite. However, because each neuron received inputs from many presynaptic neurons, the number of inputs was approximately uniform across its four dendrites.

All synaptic weights were set to $w=\SI{0.0063}{\micro\siemens}\times4/63=\SI{0.0004}{\micro\siemens}$. Each neuron received a sustained somatic current of \SI{0.9}{\nano\ampere}. To prevent artificial synchronization due to identical initial spike phases, the onset times of these currents were drawn independently from a uniform distribution over the first \SI{50}{\milli\second} of the simulation. Synaptic coupling was disabled for the first \SI{50}{\milli\second} and then switched to its specified value. For each value of $L_{\mathrm{gap}}$, simulations were performed using 10 different random seeds.

Network synchrony was quantified using the spike time tiling coefficient (STTC) \citep{CuttsEglen2014}, averaged over all pairs of neurons. We used STTC because the dynamics of the coupled network differed substantially from those of isolated limit-cycle oscillators, making phase-based measures inappropriate. For two spike trains $A$ and $B$, let $T_A$ and $T_B$ denote the fractions of the recording duration covered by windows of $\pm\Delta t$ around spikes in each train. Let $P_A$ ($P_B$) denote the fraction of spikes in $A$ ($B$) that occur within $\pm\Delta t$ of a spike in $B$ ($A$). The STTC is defined as
\begin{align}
\mathrm{STTC}_{AB}=\frac{1}{2}\left[\frac{P_A-T_B}{1-P_A T_B}+\frac{P_B-T_A}{1-P_B T_A}\right].\label{eq:sttc}
\end{align}
We used $\Delta t=\SI{0.1}{\milli\second}$. For perfectly synchronous spike trains, $P_A=P_B=1$, giving $\mathrm{STTC}_{AB}=1$. For mutually independent and sufficiently long spike trains, the expected fraction of spikes in $A$ that fall within the windows around spikes in $B$ is $T_B$, and the corresponding fraction for spikes in $B$ is $T_A$. Thus, $P_A=T_B$ and $P_B=T_A$ in expectation, yielding $\mathrm{STTC}_{AB}=0$.

\subsection{Two-compartment model}

To examine the validity and generality of the SDA-based mechanism identified in the multicompartment model, we introduced a reduced two-compartment model with a somatic voltage $v_s$ and an AIS voltage $v_a$. The soma was described by a leaky integrate-and-fire (LIF) model and the AIS by a quadratic integrate-and-fire (QIF) model \citep{GerstnerEtAl2014}. The QIF model captures the nonlinear dynamics of spike initiation near the firing threshold while retaining a simple form suitable for theoretical analysis:
\begin{align}
    \begin{split}
    &\dot v_s=-v_s-\frac{v_s-v_a}{r}+I_0\\
    &\dot v_a=bv_a^2+\frac{v_s-v_a}{r}-c\\
    &\mathrm{if}\ v_a>v_{\mathrm{th}},\ \mathrm{then}\ v_s,v_a\gets v_0.
    \end{split}
    \label{eq:2single}
\end{align}
Here, $b$ controls the curvature of the quadratic nonlinearity governing AIS spike generation, $c$ represents a constant outward bias, and $r$ represents the resistance between the soma and AIS. Unless otherwise noted, parameters were fixed at $b=0.4$, $c=0.1$, $v_{\mathrm{th}}=2.5$, $v_0=0$, and $I_0=3.0$, and the equations were integrated using the forward Euler method with $\mathrm{d}t=0.01$. Distal relocation of the AIS, corresponding to an increase in $L_{\mathrm{gap}}$, was modeled by increasing $r$. We examined the dependence of the rheobase, defined as the minimum $I_0$ required to elicit firing, the firing period, and the axial current $(v_s-v_a)/r$ on $r$.

For a network of $N$ two-compartment neurons, we introduced all-to-all excitatory coupling, with synaptic pulses delivered after a delay $d=1.9$ following each presynaptic spike:
\begin{align}
\begin{split}
&\dot v_{s,i}
=-v_{s,i}-\frac{v_{s,i}-v_{a,i}}{r}+I_0+\frac{I_{\mathrm{syn}}}{N-1}\sum_{j(\ne i)}\sum_n\delta\!\left(t-t_j^{(n)}-d\right)\\
&\dot v_{a,i}
=bv_{a,i}^2+\frac{v_{s,i}-v_{a,i}}{r}-c\\
&\mathrm{if}\ v_{a,i}(t)>v_{\mathrm{th}},\ \mathrm{then}\ v_{s,i}(s)=v_{a,i}(s)=v_0\ \mathrm{for}\ s\in(t,t+\tau].
\end{split}
\label{eq:2net}
\end{align}
Here, $\delta(\cdot)$ is the Dirac delta function and $t_j^{(n)}$ denotes the time of the $n$th spike of neuron $j$. We set $I_{\mathrm{syn}}=8$. For numerical integration, each Dirac delta function was approximated by a rectangular pulse of width $\mathrm{d}t$ and height $1/\mathrm{d}t$. Thus, each delayed spike supplied a synaptic current of amplitude $I_{\mathrm{syn}}/[(N-1)\mathrm{d}t]=800/(N-1)$ for one time step. The refractory period $\tau$ was set to 0.4 times the firing period of an isolated neuron at the same value of $r$.

We numerically integrated the network equations and quantified synchrony using the phase difference for $N=2$ and the mean STTC for $N=100$. In the two-neuron simulations, both neurons received the same sustained input current $I_0$, but its onset was delayed by 0.1 time units in one neuron to introduce a small initial phase difference.
$I_{\mathrm{syn}}$ was set to zero for $t<5$. To calculate the phase difference, we used spikes from the final 50 time units. 
We first calculated the mean interspike interval of each neuron during coupling and then took the arithmetic mean of these two values. For each spike of either neuron, we calculated the absolute time difference to the nearest spike of the other neuron and normalized it by this averaged firing period. The resulting values were folded modulo one cycle into the interval $[0,0.5]$ and averaged. In the $N=100$ simulations, $I_{\mathrm{syn}}$ was set to zero for $t<20$, and the time at which $I_0$ switched from zero to its specified value was randomized across neurons within this interval. Synaptic coupling was then enabled, and the STTC was calculated for 10 random seeds at each value of $r$.

\section{Results}

\begin{figure}[tbp]
\centering
\includegraphics[width=\textwidth]{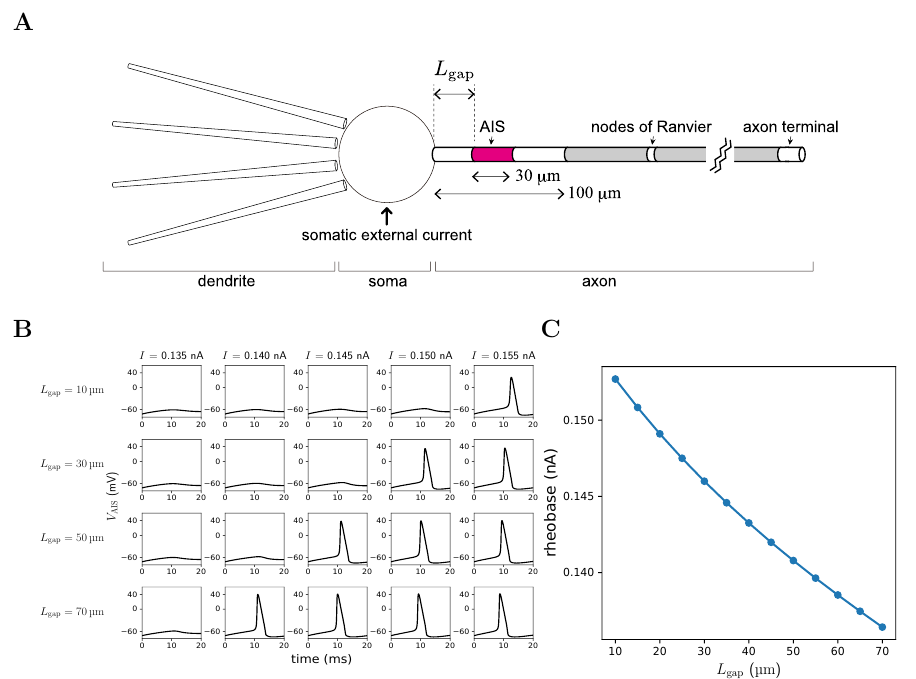}
\caption{Distal AIS relocation reduces rheobase and enhances neuronal excitability in the multicompartment model. (A) Structure of the multicompartment model. The model consists of a soma, dendrites, unmyelinated axonal segments, an axon initial segment (AIS, highlighted region), myelinated axonal segments, nodes of Ranvier, and an axon terminal. External current is injected into the soma. The soma--AIS distance, $L_{\mathrm{gap}}$, is defined as the distance from the distal end of the soma to the proximal end of the AIS and is varied to model AIS relocation. (B) AIS membrane potential traces for different combinations of the soma--AIS distance $L_{\mathrm{gap}}$ and the amplitude of sustained somatic current injection. The injected current increases from left to right, whereas $L_{\mathrm{gap}}$ increases from top to bottom. As the current increases, the response changes from subthreshold depolarization to action-potential firing. The minimum current required to evoke an action potential decreases with increasing $L_{\mathrm{gap}}$. (C) Rheobase, defined as the minimum sustained somatic current required to evoke an action potential, as a function of $L_{\mathrm{gap}}$.}
\label{fig:mc_rheobase}
\end{figure}

\subsection{AIS relocation enhances excitability while reducing firing rate}

We first investigated how AIS relocation affects the excitability and firing dynamics of individual neurons using a biophysically detailed multicompartment model implemented in the NEURON simulator. The model incorporated an AIS with high densities of voltage-gated Na$^+$ and K$^+$ channels, along with a soma, dendrites, and axonal compartments (Fig.~\ref{fig:mc_rheobase}A; see Methods for details). To model AIS relocation, we varied the soma--AIS distance $L_{\mathrm{gap}}$ while keeping the AIS length fixed.

We examined how AIS relocation affects neuronal excitability by measuring the rheobase, defined as the minimum sustained somatic current required to evoke an action potential that propagates to the axon terminal. As $L_{\mathrm{gap}}$ increased, action potentials could be evoked by smaller sustained currents (Fig.~\ref{fig:mc_rheobase}B), and the rheobase decreased monotonically (Fig.~\ref{fig:mc_rheobase}C). These results demonstrate that distal AIS relocation enhances neuronal excitability, consistent with previous theoretical and experimental findings \citep{GulledgeBravo2016,GoethalsBrette2020,FeketeEtAl2021}.

\begin{figure}[tbp]
\centering
\includegraphics[width=\textwidth]{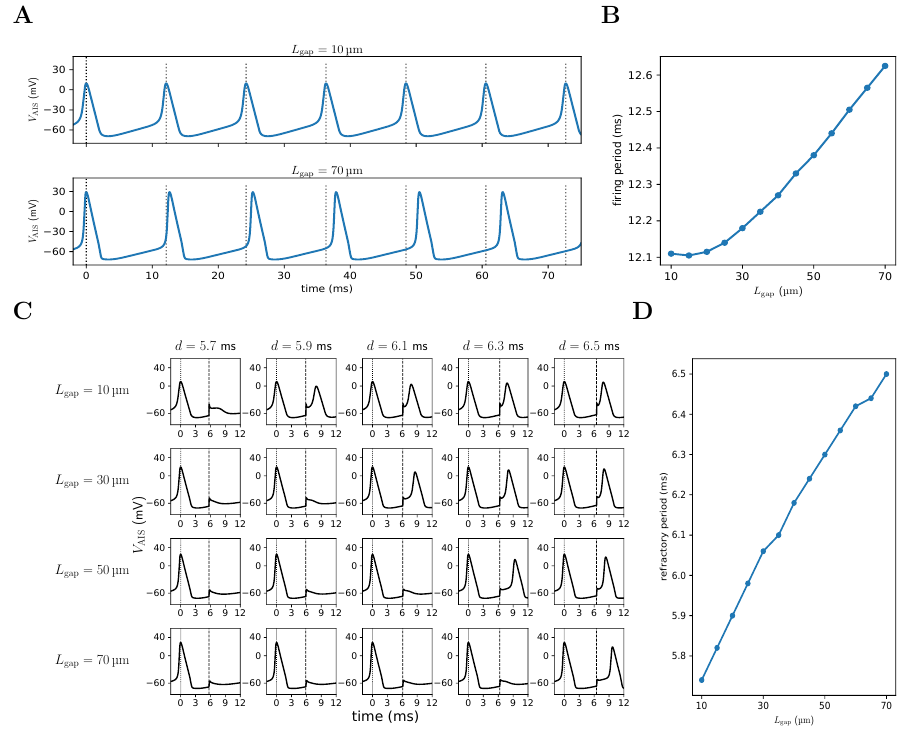}
\caption{Distal AIS relocation generally increases the firing and refractory periods of the multicompartment neuron model under sustained somatic current injection. (A) AIS membrane potential traces for $L_{\mathrm{gap}}=\SI{10}{\micro\metre}$ (top panel) and $L_{\mathrm{gap}}=\SI{70}{\micro\metre}$ (bottom panel), aligned to the peak of a reference AIS spike at $t=0$. The firing period is longer at $L_{\mathrm{gap}}=\SI{70}{\micro\metre}$ than at $L_{\mathrm{gap}}=\SI{10}{\micro\metre}$. (B) Firing period, calculated as the mean interspike interval of AIS spikes, as a function of $L_{\mathrm{gap}}$. (C) AIS membrane potential traces in response to a brief, strong rectangular current pulse (\SI{70}{\nano\ampere}, \SI{0.02}{\milli\second}) applied to the soma after the peak of a reference spike. Different panels correspond to different combinations of $L_{\mathrm{gap}}$ and the delay $d$ between the reference spike peak and the onset of the current pulse. 
The dotted vertical line indicates the peak of the reference spike ($t=0$), whereas the dashed vertical line indicates the onset of the current pulse ($t=d$). As $L_{\mathrm{gap}}$ increases, a longer delay is required for the pulse to evoke another action potential. (D) Refractory period, defined as the shortest delay after the peak of a reference spike at which the somatic current pulse can evoke another action potential, as a function of $L_{\mathrm{gap}}$.}
\label{fig:mc_period_current}
\end{figure}

Although increased neuronal excitability is often associated with higher firing rates, we found that distal AIS relocation produced the opposite effect on repetitive firing. Under a fixed sustained somatic current, the firing period generally increased with $L_{\mathrm{gap}}$, indicating a reduction in firing rate (Fig.~\ref{fig:mc_period_current}A, B). We also measured the refractory period, defined as the shortest delay after a reference spike at which an additional current pulse could evoke another spike. The refractory period showed a similar increase with $L_{\mathrm{gap}}$ (Fig.~\ref{fig:mc_period_current}D). At small soma--AIS distances, where strong electrical coupling to the soma and dendrites imposes a large capacitive load on the AIS, the firing period instead decreased as $L_{\mathrm{gap}}$ increased from \SI{10}{\micro\metre} to \SI{15}{\micro\metre}. Beyond this short-distance regime, distal AIS relocation increased both the firing period and refractory period despite decreasing the rheobase. Thus, AIS relocation can enhance neuronal excitability while reducing the firing rate, revealing a dissociation between the threshold for spike initiation and repetitive firing dynamics.

\begin{figure}[tbp]
\centering
\includegraphics[width=\textwidth]{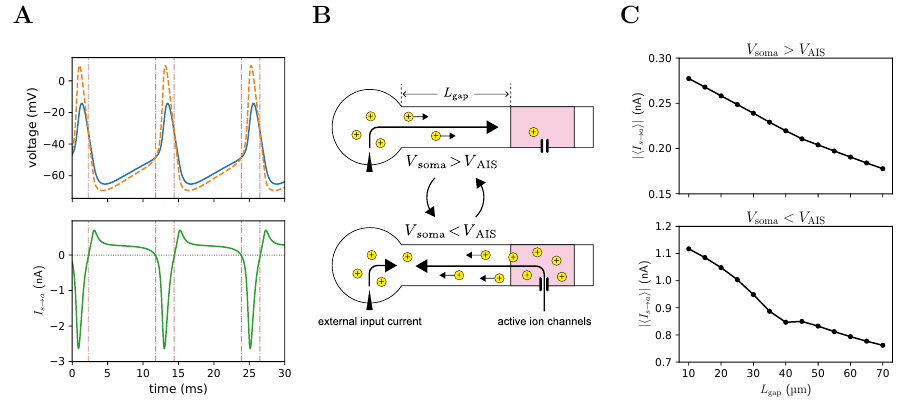}
\caption{Somato--AIS Drive Alternation (SDA) during repetitive firing. (A) Somatic (blue solid line) and AIS (orange dashed line) membrane potentials (top panel) during sustained somatic current injection of \SI{0.9}{\nano\ampere} at $L_{\mathrm{gap}}=\SI{10}{\micro\metre}$. Near spike initiation, the AIS membrane potential exceeds the somatic membrane potential due to the nonlinear activation of high-density voltage-gated ion channels at the AIS. In contrast, during the interspike interval, sustained somatic current injection maintains the somatic membrane potential above the AIS membrane potential. The resulting reversal of the voltage gradient changes the direction of the axial current between the soma and AIS (bottom panel). (B) Schematic illustration of SDA. (C) Magnitudes of the axial current averaged separately over periods of soma-to-AIS drive ($V_{\mathrm{soma}}>V_{\mathrm{AIS}}$, top panel) and AIS-to-soma drive ($V_{\mathrm{soma}}<V_{\mathrm{AIS}}$, bottom panel) as functions of $L_{\mathrm{gap}}$.}
\label{fig:single_cell_current}
\end{figure}

To understand the mechanism underlying these opposing effects, we examined the membrane potentials of the soma and AIS during repetitive firing. We found that their relative membrane potentials reversed periodically during each firing cycle (Fig.~\ref{fig:single_cell_current}A, top). Near spike initiation, the AIS depolarizes rapidly due to the nonlinear activation of its high-density voltage-gated ion channels, causing its membrane potential $V_{\mathrm{AIS}}$ to exceed the somatic membrane potential $V_{\mathrm{soma}}$. In contrast, during the interspike interval, sustained current injection into the soma maintains $V_{\mathrm{soma}}>V_{\mathrm{AIS}}$. These alternating voltage gradients reverse the direction of the axial current between the two compartments. Thus, the AIS drives somatic depolarization near spike initiation, whereas the soma drives AIS depolarization during the interspike interval. We term this periodic reversal of electrical drive Somato--AIS Drive Alternation (SDA).

This alternation allows AIS relocation to affect spike initiation and repetitive firing differently. When the AIS drives the soma near spike initiation, the axial current $I_{s\rightarrow a}$, defined as positive from the soma toward the AIS, is negative and flows from the AIS toward the soma (Fig.~\ref{fig:single_cell_current}A, B). Because the soma and dendrites have a large membrane capacitance, this current imposes an electrical load on spike initiation. Increasing $L_{\mathrm{gap}}$ increases the axial resistance and reduces the magnitude of this current, thereby decreasing the electrical load on the AIS (Fig.~\ref{fig:single_cell_current}B). Consistent with this mechanism, the magnitude of the negative axial current decreased with $L_{\mathrm{gap}}$ (Fig.~\ref{fig:single_cell_current}C, bottom). This reduction in electrical load facilitates spike initiation and explains the decrease in rheobase.

Conversely, when the soma drives the AIS during the interspike interval, the axial current flows from the soma toward the AIS, providing the depolarizing drive required for the next spike (Fig.~\ref{fig:single_cell_current}B). Increasing the soma--AIS distance reduces this current, slowing the depolarization of the AIS toward the firing threshold (Fig.~\ref{fig:single_cell_current}C, top). As a result, the interspike interval becomes longer, leading to a reduction in firing rate. Thus, the increased axial resistance associated with distal AIS relocation has two opposing consequences: it reduces the electrical load on the AIS during spike initiation, enhancing excitability, while weakening the depolarizing drive from the soma during the interspike interval, reducing firing rate. SDA therefore provides a mechanism through which AIS relocation can differentially regulate the threshold for spike initiation and the dynamics of repetitive firing.

\subsection{AIS relocation destabilizes in-phase synchrony between two neurons}

We next investigated how the changes in single-neuron firing dynamics induced by AIS relocation affect synchronization between neurons. To this end, we simulated two identical multicompartment neurons coupled bidirectionally through excitatory synapses with a transmission delay (Eq.~\eqref{eq:exp2syn}; see Methods for details). To introduce a small initial phase difference, we initiated sustained somatic currents in the two neurons with a slight temporal offset and enabled synaptic coupling after an initial uncoupled period. Synchrony was quantified by the phase difference between the two neurons, defined as the mean spike-time difference normalized by the uncoupled firing period. Phase differences of 0 and 0.5 correspond to in-phase and antiphase firing, respectively.

\begin{figure}[tbp]
  \centering
  \includegraphics[width=\textwidth]{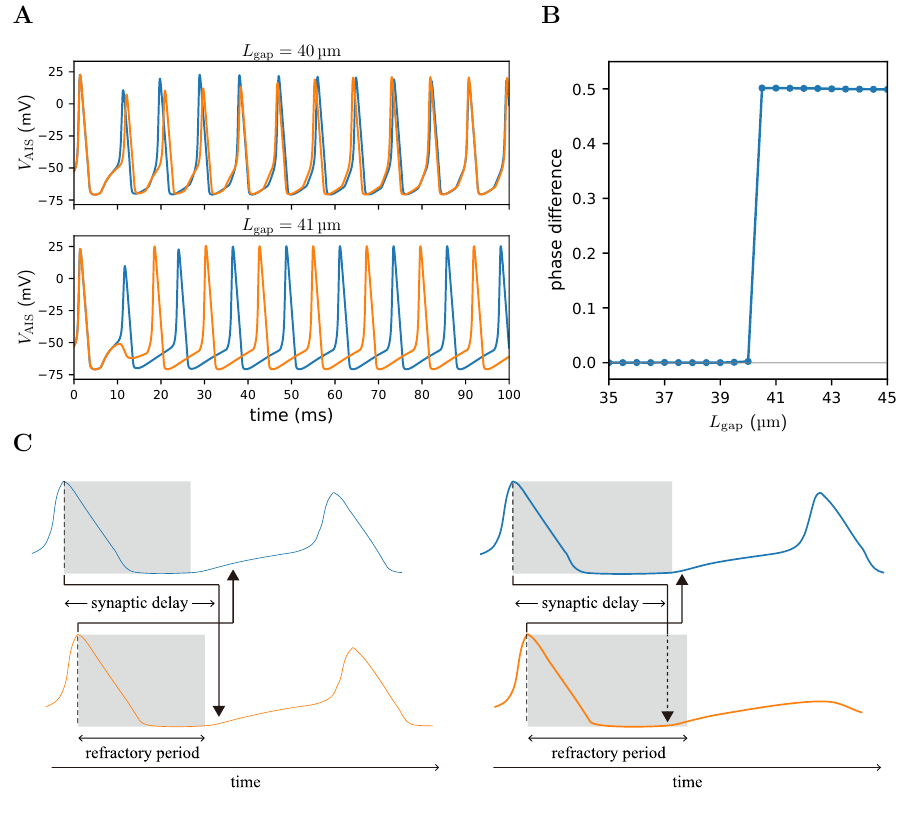}
  \caption{Distal AIS relocation destabilizes in-phase synchrony between two mutually coupled multicompartment neurons. (A) AIS membrane potential traces of the two neurons at $L_{\mathrm{gap}}=\SI{40}{\micro\metre}$ (top panel) and $L_{\mathrm{gap}}=\SI{41}{\micro\metre}$ (bottom panel). Both neurons receive a sustained somatic current of \SI{0.9}{\nano\ampere}, and the synaptic delay between them is \SI{2.0}{\milli\second}. The neurons exhibit stable in-phase synchronization at $L_{\mathrm{gap}}=\SI{40}{\micro\metre}$, whereas they transition to antiphase firing after a brief initial transient at $L_{\mathrm{gap}}=\SI{41}{\micro\metre}$. (B) Phase difference
after the initial transient, defined as the mean spike-time difference normalized by the uncoupled firing period, as a function of $L_{\mathrm{gap}}$. (C) Schematic illustrations of how the longer refractory period caused by distal AIS relocation disrupts in-phase synchrony. Consider two neurons firing nearly in phase with a small initial phase difference. When the refractory period is short, synaptic inputs from the other neuron arrive after the refractory period in both neurons, allowing both to fire in response (left panel). In contrast, when the refractory period is longer, the synaptic input to one neuron arrives during its refractory period, while the input to the other arrives after its refractory period. As a result, only one neuron fires in response to the synaptic input, disrupting in-phase synchrony (right panel).}
\label{fig:mc_two_neuron}
\end{figure}

For small soma--AIS distances, the two neurons exhibited stable in-phase firing. As $L_{\mathrm{gap}}$ increased, however, the firing pattern shifted abruptly from in-phase to antiphase firing (Fig.~\ref{fig:mc_two_neuron}). At $L_{\mathrm{gap}}=\SI{40}{\micro\metre}$, the initial spike-time difference gradually decayed after the onset of synaptic coupling, and the neurons eventually fired in phase. In contrast, at $L_{\mathrm{gap}}=\SI{41}{\micro\metre}$, the neurons failed to maintain in-phase firing and instead developed an antiphase relationship (Fig.~\ref{fig:mc_two_neuron}A). Correspondingly, the phase difference remained close to 0 for $L_{\mathrm{gap}}\le\SI{40}{\micro\metre}$ but increased abruptly to approximately 0.5 at $L_{\mathrm{gap}}=\SI{41}{\micro\metre}$ (Fig.~\ref{fig:mc_two_neuron}B).

This transition can be understood from the increase in refractory period caused by distal AIS relocation (Fig.~\ref{fig:mc_period_current}D). When neuron A fires, its action potential propagates to the axon terminal, and the resulting synaptic input reaches neuron B after a transmission delay. For sufficiently large $L_{\mathrm{gap}}$, the prolonged refractory period of neuron B overlaps with the arrival of this input (Fig.~\ref{fig:mc_two_neuron}C). Consequently, neuron B, which fires slightly later than neuron A, cannot respond to the synaptic input at $L_{\mathrm{gap}}=\SI{41}{\micro\metre}$, preventing the neurons from achieving in-phase firing. Thus, distal AIS relocation destabilizes in-phase synchrony by extending the refractory period beyond the arrival time of delayed synaptic input.

\subsection{AIS relocation suppresses global synchrony in recurrent networks}

We then examined whether the suppression of in-phase synchrony observed in the two-neuron system also occurs in larger networks. We simulated an all-to-all network of 64 identical multicompartment neurons with excitatory coupling (see Methods for details). Network synchrony was quantified using the spike time tiling coefficient (STTC; Eq.~\eqref{eq:sttc}) \citep{CuttsEglen2014}, averaged over all neuron pairs.

\begin{figure}[tbp]
  \centering
  \includegraphics[width=\textwidth]{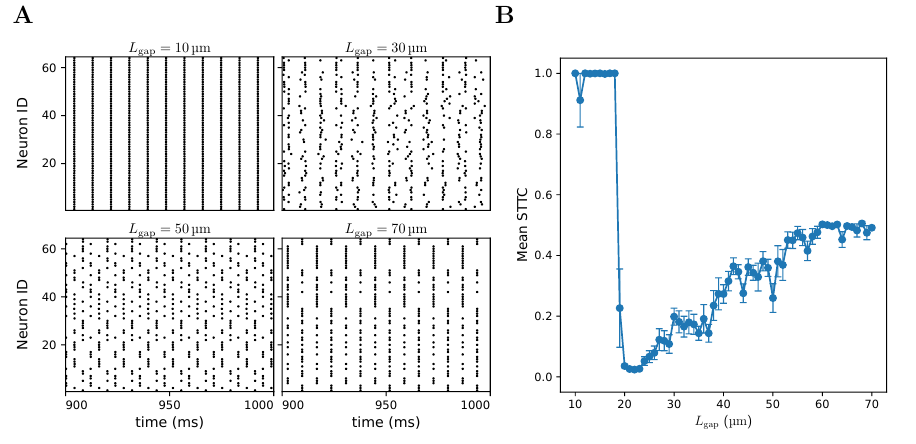}
  \caption{Suppression of global synchrony in an all-to-all network of 64 identical multicompartment neurons. (A) Raster plots of spike activity from 64 neurons for different values of $L_{\mathrm{gap}}$. (B) Spike time tiling coefficient (STTC) as a function of $L_{\mathrm{gap}}$. STTC is calculated using a coincidence window of $\Delta t=\SI{0.1}{\milli\second}$ and averaged over all neuron pairs (see Methods for details). Circles represent the mean across 10 random seeds, and error bars indicate the standard error of the mean.}
  \label{fig:mc_network}
\end{figure}

For small $L_{\mathrm{gap}}$, the network exhibited highly synchronized firing, as indicated by the vertically aligned spikes in the raster plots and a mean STTC close to 1 (Fig.~\ref{fig:mc_network}). As $L_{\mathrm{gap}}$ increased, this synchronized activity broke down, and the vertical alignment of spikes in the raster plots became progressively less pronounced (Fig.~\ref{fig:mc_network}A). Consistently, the mean STTC decreased sharply around $L_{\mathrm{gap}}=\SI{20}{\micro\metre}$ (Fig.~\ref{fig:mc_network}B). Following the loss of global synchrony, the network exhibited diverse firing patterns, including aperiodic activity and activity organized into multiple phase clusters (Fig.~\ref{fig:mc_network}A). We note that the transition occurred at a different value of $L_{\mathrm{gap}}$ than in the two-neuron system, possibly reflecting differences in the timing of synaptic inputs across the two systems. These results demonstrate that distal AIS relocation suppresses global synchrony in recurrent excitatory networks despite enhancing the excitability of individual neurons.

\subsection{SDA in a reduced two-compartment model}

To examine whether SDA provides a general mechanism underlying the opposing effects of AIS relocation on neuronal excitability and firing rate, we developed a reduced two-compartment model consisting of a soma and an AIS (Eq.~\eqref{eq:2single}). The soma was described by a leaky integrate-and-fire (LIF) model, whereas the AIS was described by a quadratic integrate-and-fire (QIF) model to capture the nonlinear dynamics of spike initiation. The two compartments were coupled through a resistance $r$, with distal AIS relocation represented by an increase in $r$.

\begin{figure}[tbp]
\centering
\includegraphics[width=\textwidth]{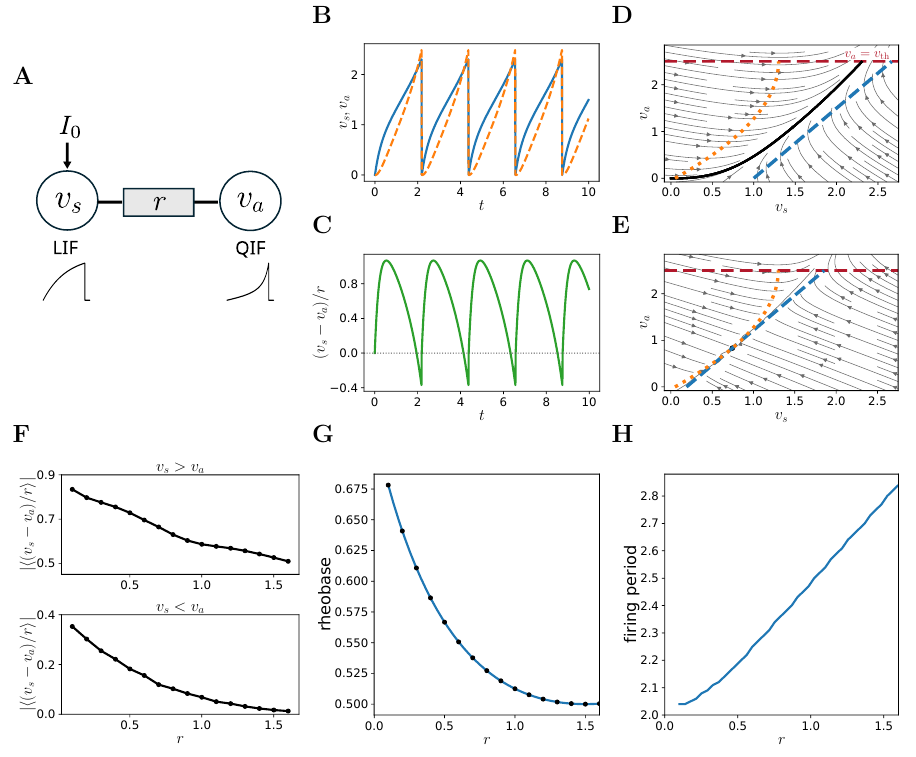}
\caption{The reduced two-compartment model reproduces SDA and the opposing effects of AIS relocation on neuronal excitability and firing rate. (A) The model consists of a soma and an AIS coupled through a resistance $r$. The soma is represented by a leaky integrate-and-fire model, whereas the AIS is represented by a quadratic integrate-and-fire model. Model parameters are $b=0.4$, $c=0.1$, $v_{\mathrm{th}}=2.5$, $v_0=0$, $r=0.5$, and $I_0=3.0$ unless stated otherwise. (B) Somatic voltage $v_s$ (blue solid line) and AIS voltage $v_a$ (orange dashed line) during repetitive firing. (C) Time course of the axial current $(v_s-v_a)/r$. (D) Phase portrait of the two-compartment model in the $(v_s,v_a)$ plane, showing a trajectory (black solid line), the $v_s$ nullcline (blue dashed line), the $v_a$ nullcline (orange dotted line), the vector field (gray arrows), and the spike threshold (red dashed horizontal line). (E) Phase portrait as in (D), but with $I_0$ set to the analytically determined rheobase ($I_0\approx 0.567$). 
(F) Magnitudes of the axial current averaged separately over periods of soma-to-AIS drive ($v_s>v_a$, top panel) and AIS-to-soma drive ($v_s<v_a$, bottom panel) as functions of $r$. (G) Rheobase as a function of $r$. The blue solid line represents the analytical prediction (Eq.~\eqref{eq:rheobase}), and the black dots represent the minimum input current $I_0$ required to elicit firing, determined by numerical integration of Eq.~\eqref{eq:2single}.
(H) Firing period as a function of $r$, obtained by direct numerical integration of Eq.~\eqref{eq:2single}.
}
\label{fig:reduced_single_cell}
\end{figure}

Despite its simplicity, the reduced model reproduced SDA observed in the multicompartment model. Following each reset, sustained current injection raised the somatic voltage $v_s$ above the AIS voltage $v_a$. As the AIS approached spike initiation, the quadratic nonlinearity caused $v_a$ to increase rapidly and exceed $v_s$ (Fig.~\ref{fig:reduced_single_cell}B, D). Consequently, the axial current $(v_s-v_a)/r$ periodically reversed direction, alternating between soma-to-AIS and AIS-to-soma drive
(Fig.~\ref{fig:reduced_single_cell}C). As $r$ increased, the magnitudes of the axial currents averaged separately over the periods of soma-to-AIS drive ($v_s>v_a$) and AIS-to-soma drive ($v_s<v_a$) both decreased (Fig.~\ref{fig:reduced_single_cell}F). Consistent with the multicompartment results, this attenuation was accompanied by a decrease in rheobase and an increase in firing period at fixed input (Fig.~\ref{fig:reduced_single_cell}G, H).

The reduced model also allows the rheobase to be determined analytically. At the onset of repetitive firing, the stable fixed point disappears through a saddle-node bifurcation, where the nullclines of $v_s$ and $v_a$ meet tangentially (Fig.~\ref{fig:reduced_single_cell}E). This condition yields the following expression for the rheobase (see Appendix for the derivation):
\begin{align}
    I_\mathrm{rh}=\frac{1}{4b(1+r)}+c(1+r).\label{eq:rheobase}
\end{align}
The first term decreases with $r$, reflecting the enhanced excitability associated with increased electrical isolation of the AIS. In contrast, the second term increases with $r$, reflecting the reduced current supplied from the soma to the AIS. The competition between these effects predicts a nonmonotonic dependence of rheobase on $r$, with rheobase decreasing at smaller $r$ but increasing at sufficiently large $r$. Thus, the reduced model provides an analytical explanation for how increased soma--AIS resistance can enhance excitability, while also revealing the limits of this effect.

\begin{figure}[tbp]
\centering
\includegraphics[width=\textwidth]{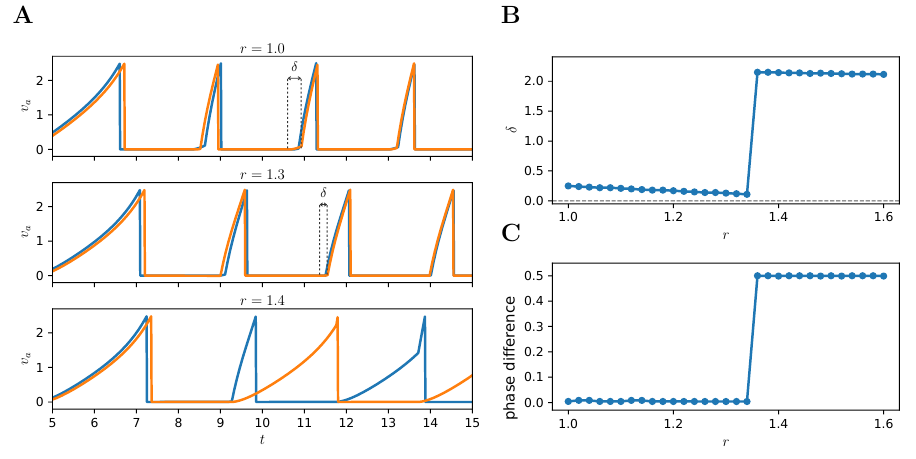}
\caption{The reduced two-compartment model reproduces the destabilization of in-phase synchrony between two mutually coupled neurons. The synaptic delay between the neurons is set to $d=1.9$, and the refractory period is set to 0.4 times the uncoupled firing period for each value of $r$. 
(A) AIS voltage traces of the two neurons at $r=1.0$ (top panel), $r=1.3$ (middle panel), and $r=1.4$ (bottom panel). The neurons exhibit in-phase synchronization at $r=1.0$ and $r=1.3$, whereas they transition to antiphase firing at $r=1.4$. The double-headed arrows in the top and middle panels indicate $\delta$, defined as the time interval between the end of the refractory period and the arrival of the next synaptic input from the other neuron. (B) The interval $\delta$ as a function of $r$. (C) Phase difference between the two neurons as a function of $r$.}
\label{fig:reduced_two_neuron}
\end{figure}

\subsection{Suppression of synchrony in networks of two-compartment neurons}

We next examined whether the reduced model also reproduces the changes in synchronization observed in the multicompartment networks. We first considered two identical two-compartment neurons coupled bidirectionally through delayed excitatory inputs ($N=2$ in Eq.~\eqref{eq:2net}). The refractory period $\tau$ was set to 0.4 times the uncoupled firing period at each $r$. At small $r$, the neurons converged to in-phase firing, whereas increasing $r$ induced a sharp transition to antiphase firing, with the phase difference increasing from approximately 0 to 0.5 (Fig.~\ref{fig:reduced_two_neuron}A, C). Thus, the reduced model reproduced the destabilization of in-phase synchrony observed in the multicompartment model.

To clarify the mechanism of this transition, we examined the timing of synaptic inputs relative to the refractory period. We defined $\delta$ as the interval between the end of a neuron's refractory period and the arrival of its next synaptic input (Fig.~\ref{fig:reduced_two_neuron}A). At small $r$, the input from the other neuron arrived shortly after the refractory period of the later-firing neuron ended. This input advanced its next spike, reducing the phase difference and stabilizing in-phase firing. As $r$ increased, $\delta$ initially decreased (Fig.~\ref{fig:reduced_two_neuron}B). However, further increases in $r$ prolonged the firing period and refractory period until the synaptic input that previously corrected the phase difference arrived during the refractory period. Because this input could no longer evoke a spike, the next effective synaptic input arrived substantially later, producing a sharp increase in $\delta$ (Fig.~\ref{fig:reduced_two_neuron}B). This change eliminated the mechanism stabilizing in-phase firing and led to the transition toward antiphase firing (Fig.~\ref{fig:reduced_two_neuron}A, C). These results confirm that the increase in refractory period associated with AIS relocation can destabilize in-phase synchrony.

\begin{figure}[tbp]
\centering
\includegraphics[width=\textwidth]{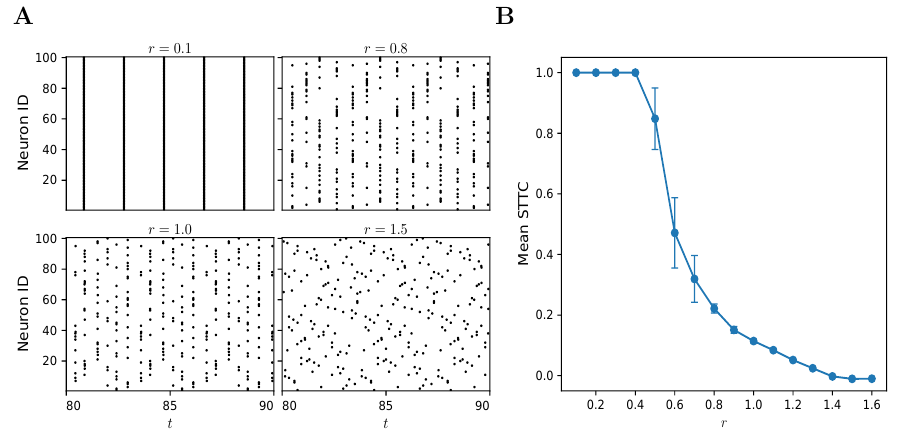}
\caption{Suppression of global synchrony in an all-to-all network of 100 identical two-compartment neurons. The synaptic delay is set to $d=1.9$, and the refractory period is set to 0.4 times the uncoupled firing period for each value of $r$. (A) Raster plots of spike activity from 100 neurons for different values of $r$. (B) Spike time tiling coefficient (STTC) as a function of $r$. STTC is calculated using a coincidence window of $\Delta t=0.1$ and averaged over all neuron pairs. Circles represent the mean across 10 random seeds, and error bars indicate the standard error of the mean.}
\label{fig:reduced_network}
\end{figure}

Finally, we examined whether this effect extends to larger networks by simulating an all-to-all network of 100 two-compartment neurons ($N=100$ in Eq.~\eqref{eq:2net}). At small $r$, the neurons fired nearly synchronously, producing vertically aligned spikes in the raster plots and a mean STTC close to 1 (Fig.~\ref{fig:reduced_network}). As $r$ increased, global synchrony broke down, giving rise to partially clustered and aperiodic firing patterns (Fig.~\ref{fig:reduced_network}A). The mean STTC decreased accordingly (Fig.~\ref{fig:reduced_network}B). Although the detailed firing patterns differed from those of the multicompartment network, the reduced network reproduced the suppression of global synchrony associated with increased soma--AIS resistance. These results support SDA as a mechanism through which AIS relocation can enhance cellular excitability while suppressing excessive network synchrony.

\section{Discussion}

We have shown theoretically that distal AIS relocation can enhance neuronal excitability while reducing firing rate and suppressing excessive network synchrony. These apparently opposing effects arise from Somato--AIS Drive Alternation (SDA), in which the direction of electrical drive between the soma and AIS reverses during repetitive firing. This mechanism suggests a potential functional role for AIS plasticity in homeostatic regulation. Although homeostatic increases in neuronal excitability can promote excessive network activity and seizure-like states \citep{TrasandeRamirez2007,JiruskaEtAl2013}, our results show that increased responsiveness to weak inputs need not be accompanied by increased firing rates or network synchrony. AIS relocation may therefore provide a mechanism for restoring cellular excitability while preserving network stability.

The electrical interaction between the AIS and the somatodendritic compartment has been investigated in previous theoretical studies. In particular, resistive-coupling theory explains how the large electrical load of the soma and dendrites can facilitate spike initiation at a more electrically isolated AIS \citep{Brette2013,GoethalsBrette2020}. Related studies have described the soma and AIS as an electrical dipole during action-potential generation, with axial current flowing from the AIS toward the soma \citep{TelenczukEtAl2017,TelenczukEtAl2018}. SDA extends these descriptions to repetitive firing by considering the reversal of axial current during the interspike interval and its consequences for firing rate and network synchronization.

Importantly, the effects of AIS relocation are expected to depend on neuronal morphology. Previous studies have shown that the relationship between AIS position and excitability varies with the relative electrical load of the somatodendritic compartment \citep{GulledgeBravo2016,GoethalsBrette2020}. Consistent with this dependence, our reduced model predicts that increasing soma--AIS resistance can either decrease or increase rheobase, depending on model parameters. Moreover, experimental and computational studies have shown that AIS size, in addition to its position, influences neuronal firing properties \citep{EvansEtAl2015,GulledgeBravo2016}. Thus, the enhancement of excitability by distal AIS relocation is not universal, and its coexistence with reduced firing rate is expected to depend on the electrical properties of the soma and AIS. This morphology dependence may also help explain experimental observations of reduced excitability following distal AIS relocation \citep{GrubbBurrone2010}.

The effects of AIS relocation may also depend on the location of synaptic inputs and the geometry of the axon. Our model assumes a soma-originating axon and examines the consequences of changes in electrical coupling between the soma and AIS. In neurons with axon-carrying dendrites, the relationship between synaptic input and spike initiation can differ substantially \citep{KoleBrette2018,StevensEtAl2025}. Furthermore, axo-axonic synapses, such as those formed by chandelier cells, directly target the AIS, and activity-dependent AIS relocation can alter their spatial relationship with the spike initiation site \citep{WefelmeyerEtAl2015,PanVazquezEtAl2020}. Understanding how these morphological and synaptic factors interact with SDA will be an important direction for future research.

An important direction for future experiments is to test whether AIS relocation can indeed enhance neuronal excitability while reducing repetitive firing in the same neuron. This requires measuring both the threshold for spike initiation and firing frequency, rather than characterizing excitability using a single measure. Direct manipulation of axial resistance may be particularly useful because activity-dependent AIS relocation can also induce other structural and functional changes, making it difficult to isolate the effects of AIS position. For example, \citet{FeketeEtAl2021} mechanically pinched the pre-AIS axon using glass microelectrodes to increase axial resistance. Such an approach could allow the predicted opposing effects on spike initiation and repetitive firing to be tested more directly.

Finally, although our network simulations showed a reduction in global synchrony, they did not establish whether normal circuit function is preserved following desynchronization. In particular, the multicompartment network exhibited clustered and aperiodic activity rather than a uniformly asynchronous state. Further theoretical and experimental investigations are needed to determine how SDA-mediated changes in network dynamics affect information processing and contribute to neural computation in vivo. Understanding these functional consequences may reveal a broader computational role for AIS plasticity beyond the homeostatic regulation of neuronal excitability.

\section*{Acknowledgments}
In this research work we used the supercomputer of ACCMS, Kyoto University. J.T. is supported by JSPS KAKENHI Grant No. JP24K15104, and Japan Agency for Medical Research and Development (AMED) AMED-CREST JP25gm1510005s0205.

\section*{Data and code availability}
The simulation data used for Figure 5 and all original code used to reproduce the figures are publicly available at \url{https://github.com/Kousuke-Nishimoto/ais-synchrony}.

\section*{Declaration of interests}
The authors declare no competing interests.

\section*{Declaration of generative AI use}
ChatGPT (OpenAI) was used for translation, language editing, and assistance with code development and simplification. The authors take full responsibility for the content of this work.

\bibliographystyle{neuron-unsrt}
\bibliography{references}
\section*{Appendix}
\label{app:two_compartment}
\setcounter{equation}{0}
\renewcommand{\theequation}{A\arabic{equation}}
\renewcommand{\theHequation}{appendix.\arabic{equation}}
\setcounter{figure}{0}
\renewcommand{\thefigure}{A\arabic{figure}}
\renewcommand{\theHfigure}{appendix.\arabic{figure}}

We derive the rheobase of the two-compartment model exactly from its equilibrium condition, and obtain the leading asymptotic expression for its firing period by a center-manifold reduction near the saddle-node bifurcation. We consider Eq.~\eqref{eq:2single}:
\begin{align}
    \dot v_s&=-v_s-\frac{v_s-v_a}{r}+I_0,\label{eq:app_model_vs}\\
    \dot v_a&=bv_a^2+\frac{v_s-v_a}{r}-c.
    \label{eq:app_model_va}
\end{align}
Both voltages are reset to $v_0$ when $v_a$ reaches $v_{\mathrm{th}}$.

\subsection*{Equilibria and rheobase}
\label{app:rheobase}
For convenience, we write $R=1+r$. At an equilibrium, Eq.~\eqref{eq:app_model_vs} gives
\begin{equation}
    v_s=\frac{v_a+rI_0}{R}.
    \label{eq:app_somatic_nullcline}
\end{equation}
Substituting Eq.~\eqref{eq:app_somatic_nullcline} into Eq.~\eqref{eq:app_model_va} yields the exact equilibrium condition
\begin{equation}
    bv_a^2-\frac{v_a}{R}+\frac{I_0}{R}-c=0.
    \label{eq:app_equilibrium}
\end{equation}
Thus, the two equilibrium branches are
\begin{equation}
    v_a^{\pm}
    =\frac{1\pm\sqrt{1-4bR(I_0-cR)}}{2bR},\quad
    v_s^{\pm}=\frac{v_a^{\pm}+rI_0}{R}.
    \label{eq:app_equilibrium_branches}
\end{equation}
They coalesce when the discriminant vanishes, giving
\begin{equation}
    I_{\mathrm{rh}}=\frac{1}{4b(1+r)}+c(1+r).
    \label{eq:app_rheobase}
\end{equation}
The voltages at this saddle-node point are
\begin{equation}
    v_a^*=\frac{1}{2bR},
    \quad
    v_s^*=\frac{v_a^*+rI_{\mathrm{rh}}}{R}.
    \label{eq:app_fold_voltages}
\end{equation}

The resistance dependence follows directly from Eq.~\eqref{eq:app_rheobase}:
\begin{equation}
    \frac{\mathrm{d}I_{\mathrm{rh}}}{\mathrm{d}r}
    =c-\frac{1}{4b(1+r)^2}.
    \label{eq:app_rheobase_derivative}
\end{equation}
Increasing $r$ therefore lowers rheobase when $1+r<1/(2\sqrt{bc})$ and raises it when the inequality is reversed. If $bc<1/4$, the minimum over $r>0$ occurs at $r=1/(2\sqrt{bc})-1$.

\subsection*{Center-manifold reduction at the saddle-node bifurcation point}
\label{app:center_manifold}

Fix $r$ and introduce the distance above rheobase and the voltage displacements
\begin{equation}
    \mu=I_0-I_{\mathrm{rh}},
    \quad x=v_s-v_s^*,
    \quad y=v_a-v_a^*.
    \label{eq:app_shift}
\end{equation}
Substituting the shifted variables into Eqs.~\eqref{eq:app_model_vs} and \eqref{eq:app_model_va} gives the exact equations:
\begin{align}
    \dot x&=-\frac{R}{r}x+\frac{y}{r}+\mu,\label{eq:app_shifted_model_x}\\
    \dot y&=\frac{x}{r}-\frac{y}{rR}+by^2.
    \label{eq:app_shifted_model_y}
\end{align}
Let $J$ denote the Jacobian matrix of the continuous vector field with respect to the voltage displacements $(x,y)$ at fixed $\mu$. From Eqs.~\eqref{eq:app_shifted_model_x} and \eqref{eq:app_shifted_model_y},
\begin{equation}
    J(y)=\frac{\partial(\dot x,\dot y)}{\partial(x,y)}
    =\begin{pmatrix}
        -R/r & 1/r\\
        1/r & -1/(rR)+2by
    \end{pmatrix}.
    \label{eq:app_jacobian}
\end{equation}
This matrix governs the linear evolution of small voltage perturbations. At the saddle-node point $(x,y,\mu)=(0,0,0)$, we write $J_*=J(0)$. Its eigenvalues are
\begin{equation}
    0,
    \quad -\frac{R^2+1}{rR}<0.
    \label{eq:app_fold_spectrum}
\end{equation}
The negative eigenvalue describes an attracting direction along which perturbations decay, while the zero eigenvalue identifies the center direction retained in the reduction. The eigenvector of $J_*$ associated with the zero eigenvalue is $(1/R,1)^{\mathsf T}$. At $\mu=0$, the center manifold is therefore tangent to $x=y/R$.

Treating $\mu$ as a constant variable, $\dot\mu=0$, we seek a local invariant graph $x=h(y,\mu)$ of the form
\begin{equation}
    h(y,\mu)=\frac{y}{R}+A\mu+By^2
    +\mathcal{O}\!\left(|y|^3+|\mu y|+\mu^2\right).
    \label{eq:app_manifold_ansatz}
\end{equation}
The terms retained are the leading terms under the saddle-node scaling $\mu\sim y^2$. Invariance of the graph $\dot{x}=\dot{h}(y,\mu)$ requires
\begin{equation}
    A=\frac{rR}{R^2+1},
    \quad B=-\frac{br}{R^2+1}.
    \label{eq:app_center_manifold}
\end{equation}
Substituting Eqs.~\eqref{eq:app_manifold_ansatz} and \eqref{eq:app_center_manifold} into Eq.~\eqref{eq:app_shifted_model_y} produces the reduced dynamics
\begin{equation}
    \dot y\sim\alpha\mu+\beta y^2,
    \quad
    \alpha=\frac{R}{R^2+1},\quad \beta=\frac{bR^2}{R^2+1}.
    \label{eq:app_reduced_dynamics}
\end{equation}
Equivalently, the voltage rescaling $u=\beta y$ gives $\dot u\sim u^2+\alpha\beta\mu$ to leading order.

\subsection*{Firing period}
\label{app:period}

\begin{figure}[tbp]
    \centering
    \includegraphics[width=0.8\textwidth]{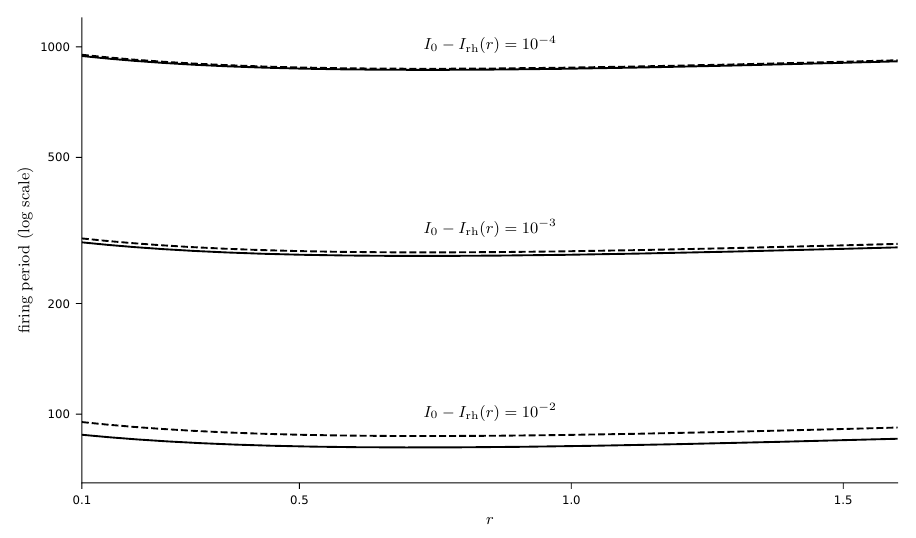}
    \caption{Convergence of the firing period to its leading asymptotic expression near rheobase. The resistance varies over $0.1\le r\le1.6$, with $b=0.4$, $c=0.1$, $v_0=0$, and $v_{\mathrm{th}}=2.5$. The input is adjusted at each $r$ as $I_0(r)=I_{\mathrm{rh}}(r)+\mu$. All three conditions, $\mu=10^{-2},10^{-3},10^{-4}$, are overlaid on the same axes in black and labeled beside their curves, from bottom to top. For each condition, the dashed curve shows Eq.~\eqref{eq:app_asymptotic_period}; the solid curve shows numerical integration of Eqs.~\eqref{eq:app_model_vs} and \eqref{eq:app_model_va}, measured from the reset $v_s=v_a=v_0$ to the first crossing of $v_a=v_{\mathrm{th}}$, without a refractory hold. The period axis is logarithmic to compare relative agreement across conditions.}
    \label{fig:app_period_vs_r}
\end{figure}

For $\mu>0$, the reduced QIF dynamics traverse the bottleneck from negative to positive $y$. Choose fixed local entry and exit coordinates $y_-<0<y_+$ within the neighborhood where the reduction applies. The passage time of the truncated QIF equation is
\begin{align}
    T
    &=\int_{y_-}^{y_+}\frac{\mathrm{d}y}{\alpha\mu+\beta y^2}
    \notag\\
    &=\frac{1}{\sqrt{\alpha\beta\mu}}
    \left[
        \arctan\!\left(y_+\sqrt{\frac{\beta}{\alpha\mu}}\right)
        -\arctan\!\left(y_-\sqrt{\frac{\beta}{\alpha\mu}}\right)
    \right].
    \label{eq:app_qif_passage}
\end{align}
As $\mu\to0^+$ at fixed $r$, the two arctangents approach $\pi/2$ and $-\pi/2$, respectively. If the reset trajectory enters the attracting side of the bottleneck and the travel times outside its neighborhood remain bounded, the bottleneck determines the leading term of the full firing period. Thus,
\begin{equation}
    T\sim
    \frac{\pi\bigl[(1+r)^2+1\bigr]}
    {\sqrt{b(1+r)^3(I_0-I_{\mathrm{rh}}(r))}}
    \quad(I_0\downarrow I_\mathrm{rh}(r)).
    \label{eq:app_asymptotic_period}
\end{equation}

Figure~\ref{fig:app_period_vs_r} shows that the numerical firing period of the two-variable model and the leading asymptotic expression have the same overall dependence on resistance, with a shallow minimum at intermediate $r$.
As $I_0$ approaches $I_{\mathrm{rh}}(r)$ from above, the two curves agree increasingly closely.
At each fixed $r$, the firing period also becomes longer as $I_0-I_{\mathrm{rh}}(r)$ decreases, consistent with the leading-order scaling $T\propto[I_0-I_{\mathrm{rh}}(r)]^{-1/2}$ in Eq.~\eqref{eq:app_asymptotic_period}.
This increase reflects the slower passage through the saddle-node bottleneck near rheobase.

\end{document}